\documentclass[aps,pre,twocolumn,showpacs,
nolongbibliography,10pt]{revtex4-2}

\usepackage[sort&compress]{natbib}
\usepackage{scalerel}
\usepackage[normalem]{ulem}
\usepackage{xcolor}
\usepackage{bm}
\usepackage{amsmath}
\usepackage{amsfonts}
\usepackage{amssymb}
\usepackage{graphicx}
\usepackage{subfigure}
\usepackage{mathtools}
\usepackage{physics}
\usepackage{dsfont}
\usepackage{float}
\usepackage{lmodern}
\usepackage[many]{tcolorbox}
\usepackage{empheq}
\usepackage{cleveref}
\usepackage{textcomp}
\newcommand{\scs}{\scriptscriptstyle}

\begin{document}

\title{Chaotic tumbling of a dielectric spheroid driven by optical radiative forces}
\author{Evgeny N. Bulgakov$^1$}
\author{Dmitrii N. Maksimov$^{1,2}$}
\affiliation{$^1$LV Kirensky Institute of Physics, Federal Research Centre KSC SB RAS, 660036, Krasnoyarsk, Russia}
\affiliation{$^2$IRC SQC, Siberian Federal University, 660041, Krasnoyarsk, Russia}

\date{\today}

\begin{abstract}
We consider a spheroidal dielectric particle subject to optical radiation force and torque induced by counter-propagating plane waves. It is found that with certain values of parameters the rotational dynamics can be mapped onto a nonlinear parametrically driven gravitational oscillator, which is known as a classical model leading to deterministic chaos. It is demonstrated that precessional tumbling of the particle limits to a strange attractor. Our simulations show that the strange attractor can be observed at room temperature and atmospheric pressure.  
\end{abstract}
\maketitle


\section{introduction}  Optomechanical platforms have drawn considerable attention due to their widespread applicability in precision metrology, quantum measurement techniques, and optical manipulation \cite{Aspelmeyer2014, Toftul2024a, yang2025optical}.
Such systems display a broad range of nonlinear behaviors, including dynamical multi-stability
\cite{Marquardt2006, ludwig2008optomechanical, lorch2014laser, Ma2020, fu2022optomechanically}, chaos \cite{Carmon2007, bakemeier2015route, NavarroUrrios2017, djorwe2018frequency, roque2020nonlinear, Zhu2023, Zhang2024c, Saiko2025, Bulgakov2026},
frequency comb generation \cite{Hu2021, Liu2024},
and solitons \cite{Zhang2021a}. Nonlinear phenomena have been extensively explored in various cavity optomechanical setups, where an optical bosonic mode interacts with a mechanical \cite{Zhang2024b, Das2023, Xu2024, bibak2023dissipative, Liang2024} and a magnon mode \cite{Shen2022, Li2023a}. Within the realm of classical physics, nonlinear effects, such as Hopf bifurcation leading to a limit cycle attractor \cite{Svak2018, Simpson2021}, can be realized using optical tweezers, which enable the manipulation of sub-micron particles through optical forces generated by tightly focused light beams \cite{Polimeno2018, Pesce2020}. More recently, non-linear bistability  for a levitated particle was reported in pulsed optical traps \cite{vernon2025non}.

Over the past decades, we have seen a surge of interest in the levitodynamics of non-spherical particles \cite{Simpson2007, Yan2007, Xu2008, Simpson2011, Li2016, Hoang2016}. Since the spherical symmetry is lowered, applying a torque to a non-spherical particle induces rotational motion that intricately couples with the translational degrees of freedom. The research on such particles scopes non-conservative dynamics \cite{Simpson2010, Simpson2014} and optical sorting \cite{Chang2014, Jakl2014} of aspheric particles, oscillations of elliptical particles \cite{Mihiretie2014}, application of Laguerre-Gaussian beams \cite{Qu2015}, as well as works on rotation \cite{Reimann2018, Ahn2018, Nalimov2020,zeng2023gradient, Bulgakov2025}, tumbling \cite{Mihiretie2012}, and reorientation \cite{Edlund2022} of aspheric particles. levitated micro- and nanorotors find applications
in torque sensing \cite{Ahn2020}, which requires precision control over rotational dynamics. Recently, rotation of a levitated anisotropic scatterer was demonstrated both around the short \cite{Zielinska2023} and long axis \cite{zielinska2024long}.

 In a linearly polarized Gaussian
beam, the long axis of an axially symmetric aspheric particle tends to align with the
polarization direction of the trapping laser \cite{hoang2016torsional,bang2020five, Gao2024}.  In this work, we numerically investigate the torsional vibration a field-aligned spheroidal dielectric particle due to modulation of the optical trapping force in light of possible routes to deterministic chaos \cite{Lichtenberg2013}. As rotational dynamics is described by bounded variables, we set the goal to map the optomechanical model to a parametrically driven gravity oscillator, which has served as one of the seminal models for deterministic chaos \cite{leven1981chaotic, gitterman2010chaotic}.


\section{The system} 
\begin{figure}[t!]
\includegraphics[width=0.30\textwidth,height=.28\textwidth,trim=13.5cm 15cm 12cm 10cm,clip]{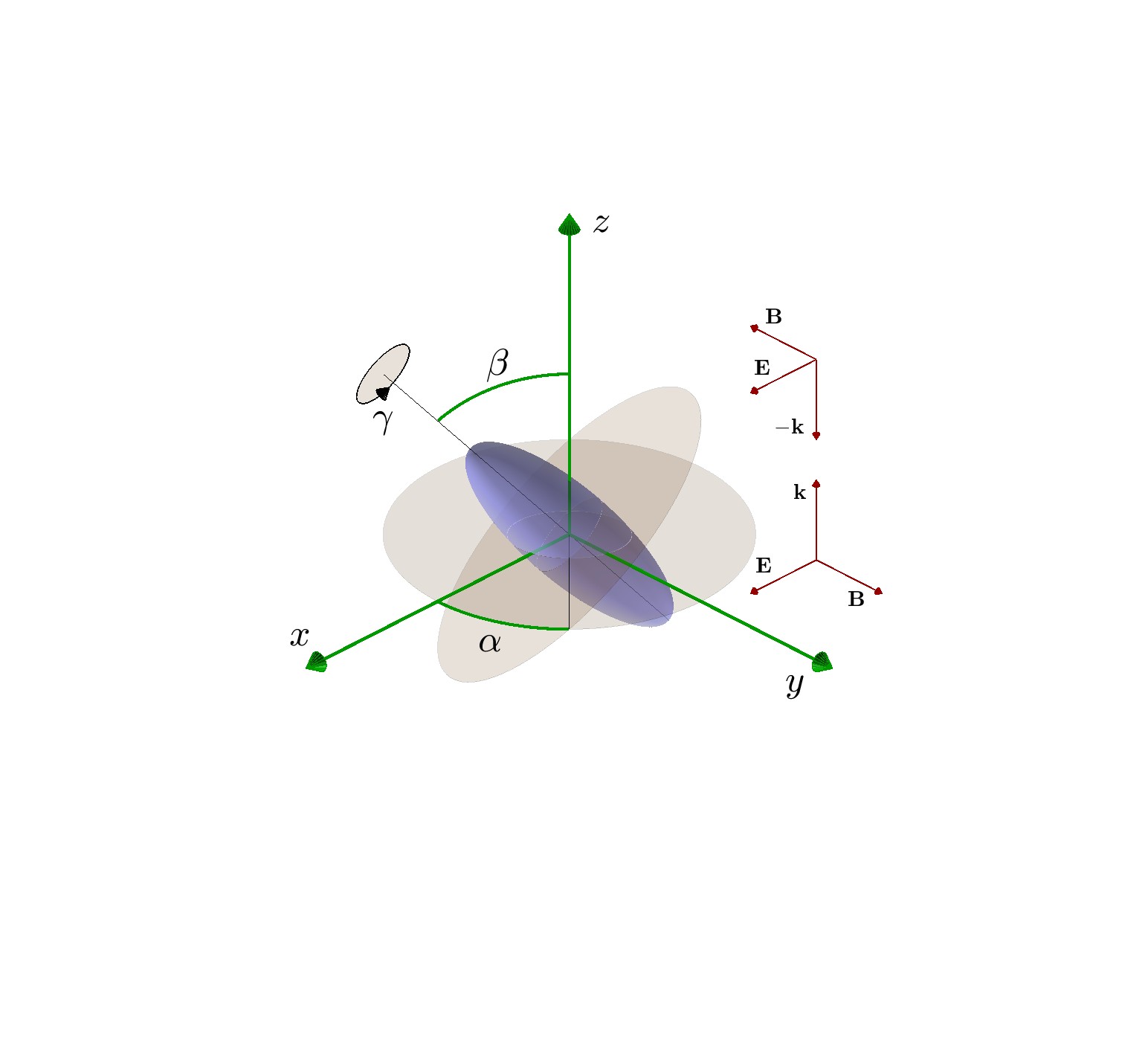}
\caption{Spheroidal dielectric particle subject to electromagnetic field of two coherent counter-propagating waves of the same frequency and intensity; ${\bf E}$ -- electric vector, ${\bf B}$ -- magnetic vector, ${\bf k}$ -- wave vector. The orientation of the long axis is given by the Euler angles $\alpha$ and $\beta$ are the precession and the nutation angles, correspondingly.}
\label{fig1}
\end{figure}

We consider a dielectric particle subject to electromagnetic field of two coherent counter-propagating plane waves with the same wavelength and intensity, as shown in Fig.~\ref{fig1}. The particle is a prolate dielectric spheroid, $\epsilon=12$, with a semi-minor axis of length $R_{\scs{\perp}}=0.15~{\mu m}$, and a semi-major axis $R_{\scs{\parallel}}=R_{\scs{\perp}}/0.7$. The particle material density is ${\rho_0=2.33\cdot10^3~{\rm kg/m^3}}$. The plane waves are linearly polarized and have the same orientation of the electric vectors aligned with the $x$-axis.
In our simulations, we assumed wavelength $\lambda=1.55 ~{\rm \mu m}$ and the radiant flux density $W_0=1072~{\rm mW/\mu m^2}$. This intensity is higher than usual for optomechanical experiments, yet it is still three orders of magnitude lower than the intensity of laser breakdown in clean dry air under normal conditions \cite{Thiyagarajan2012}.
The waves propagate in air under normal conditions with viscosity 
$\nu=1.81\cdot 10^{-5} ~ {\rm Pa \cdot sec}$.

Our goal is to investigate dynamics of the system by solving the equations of motion, i.e. Newton's second law of motion complemented with Euler's equations, for the translational $x,y,z$ and the rotational $\alpha,\beta,\gamma$ variables, see Fig.~\ref{fig1}, with $\alpha$ as the precession angle, $\beta$ is the nutation angle, and with  $\gamma$ being the third Euler angle describing the proper rotation around the long axis of the spheroid. Viscous friction is accounted for by relaxation terms introduced via the Perrin friction factors \cite{Perrin1934}. Due to the high dielectric contrast, the resonant frequencies are close to the beam wavelength. So, the analytic results  for the optical force and torque on dielectric Rayleigh spheroids \cite{li2015trapping} do not apply. Therefore, the optical force and torque acting on the particle are calculated with the standard formulas involving surface integrals the electromagnetic stress tensor; see, e.g.,~\cite{Simpson2007}. The electromagnetic field with account of scattering is obtained through full-wave simulations with application of the extended boundary condition method \cite{barber1975scattering, Mishchenko2002}. The list of formulas used in the simulation procedure is presented in Appendix A. 

\section{Relaxation to equilibrium} 
\begin{figure}[t!]
\includegraphics[width=0.5\textwidth,height=.23\textwidth,trim=2cm 7cm 2cm 8cm,clip]{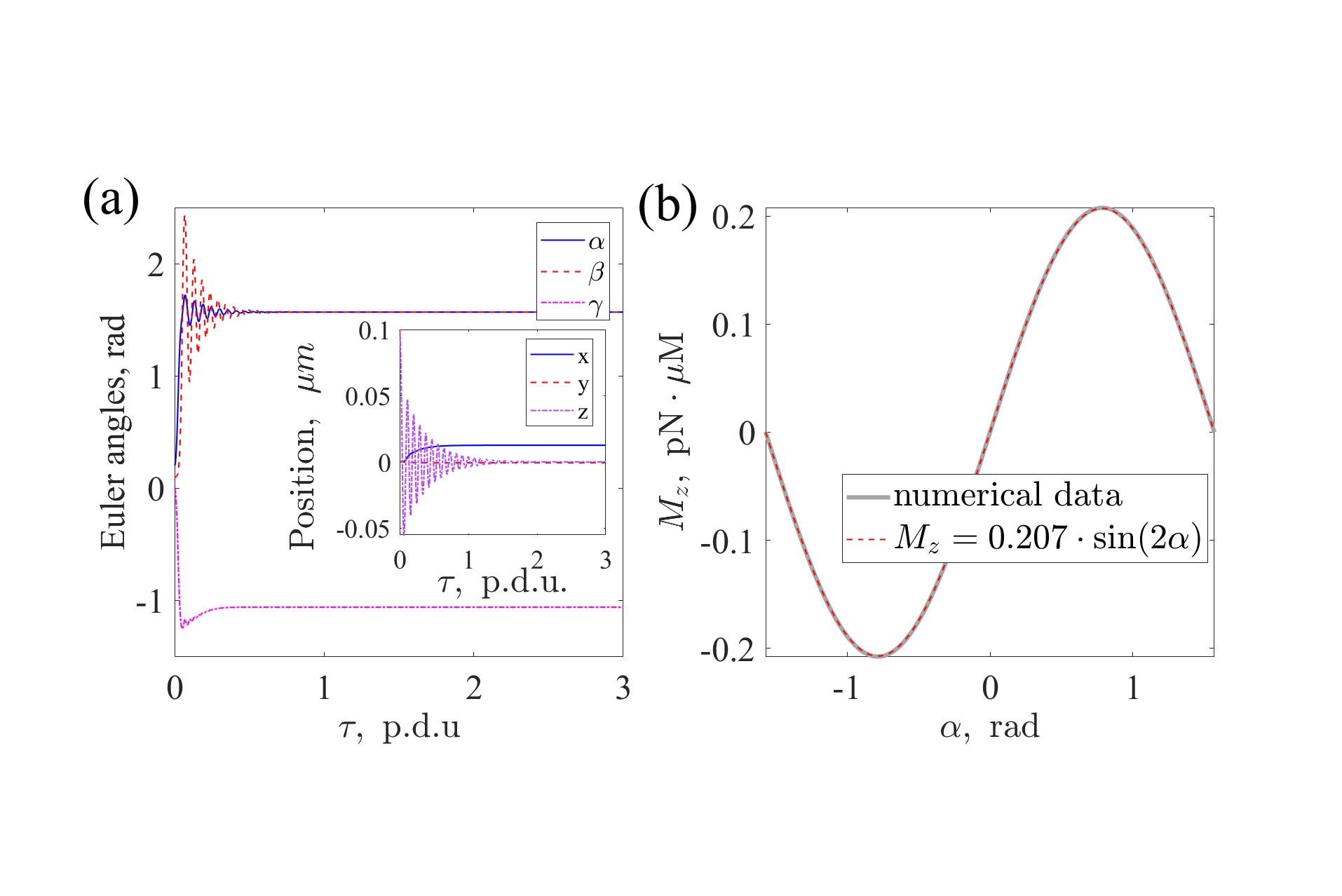}
\caption{Dynamics of dielectric spheroid. (a) Relaxation to the equilibrium. (b) $M_z$ component of the torque. The subplot compares the data obtained by full-wave simulations and Eq.~\eqref{torque}.}
\label{fig2}
\end{figure}

A stable equilibrium is expected when the major axis of the particle aligns with the $x$-axis, $\beta=\pi/2, ~\alpha=\pi/2$, perpendicularly to the axis of the beam, and the particle is positioned at the antinodes of the electromagnetic field. Assuming that the origin of the coordinate system is in the antinode, the equilibrium positions are $~z=0, ~\pm \lambda/2, ~\pm \lambda, ~\pm 3\lambda/2, ~\ldots$. Note that plane waves do not produce a lateral force in the equilibrium configuration, so the particle comes to a halt in the lateral plane under the action of the drag force. This dynamic picture is exemplified in Fig.~\ref{fig2}~(a). 

One simple motion about the equilibrium position is oscillations in the first Euler angle, $\alpha$, with $\beta=\pi/2$ and $z=0$. These oscillations occur under the action of the $z$-component of the torque, $M_z$, which can be well described by the leading term of the Fourier series expansion in $\alpha$
\begin{equation}\label{torque}
M_z=M_0\sin(2\alpha),
\end{equation}
see Fig.~\ref{fig2}~(b).
The equation of motion can be written as 
\begin{equation}\label{motion1}
I_{1}\frac{d^2\alpha}{dt^2}=M_z(\alpha)- C_{1} \frac{d \alpha}{d t},
\end{equation}
where $I_{1}$ is the moment of inertia with respect to the semi-minor axis, and $C_1$ is the viscosity dependent Perrin friction factor for rotation around a semi-minor axis \cite{Perrin1934}. It is convenient to rewrite Eq.~\eqref{motion1} in terms of $\theta=2\alpha-\pi$ and use dimensionless parameters 
\begin{equation}\label{param}
\tau=t \cdot \sqrt{\frac{2M_0}{I_1}}, \ \ b= \frac{C_1}{\sqrt{2M_0 I_1}},
\end{equation}
then the equation of motion reads
\begin{equation}\label{motion2}
\frac{d^2\theta}{d \tau^2}+b\frac{d \theta}{d \tau}+\sin(\theta)=0.
\end{equation}
Equation~\eqref{motion2} is nothing more than the equation of motion of the simple gravity pendulum with friction.

\section{Time-modulation and chaos} Assume now that the electromagnetic field is time-modulated with frequency $\omega \ll 2\pi c/\lambda$
\begin{equation}
W(t)=W_0[1+\rho\cos(\omega t)],
\end{equation}
where dimensionless $\rho$ is a constant parameter.
In the quasi-static approximation we can write
\begin{equation}
M_z=M_0[1+\rho\cos(\omega t)],
\end{equation}
and Eq.~\eqref{motion2} can be rewritten as
\begin{align}\label{motion3}
& \frac{d^2\theta}{d \tau^2}+b\frac{d \theta}{d \tau}+[1+\rho \cos(\Omega \tau)]\sin(\theta)=0, \nonumber \\
& \Omega=\omega \cdot \sqrt{\frac{I_1}{2M_0}}.
\end{align}
Equation~\eqref{motion3} is the well-known equation of motion of the parametrically driven damped gravitational pendulum. The study of Eq.~\eqref{motion3} has a long history. It is known that depending on the values of the parameters it can exhibit both regular and chaotic dynamics. A comprehensive review on the subject is given in \cite{gitterman2010chaotic}. Here we would like to point out that Eq.~\eqref{motion3} is one of the classical mathematical models that lead to deterministic chaos. One fascinating feature found by Leven and Koch is the emergence of a strange attractor \cite{leven1981chaotic}, which is a fractal bounded region of a non-integer dimension in the phase space of a dissipative dynamical system where trajectories converge while simultaneously exhibiting exponential sensitivity to initial conditions \cite{Lichtenberg2013}.

\begin{figure*}[t!h!]
\includegraphics[width=0.96 \textwidth,height=.6\textwidth,trim=2cm 1cm 2cm 2cm,clip]{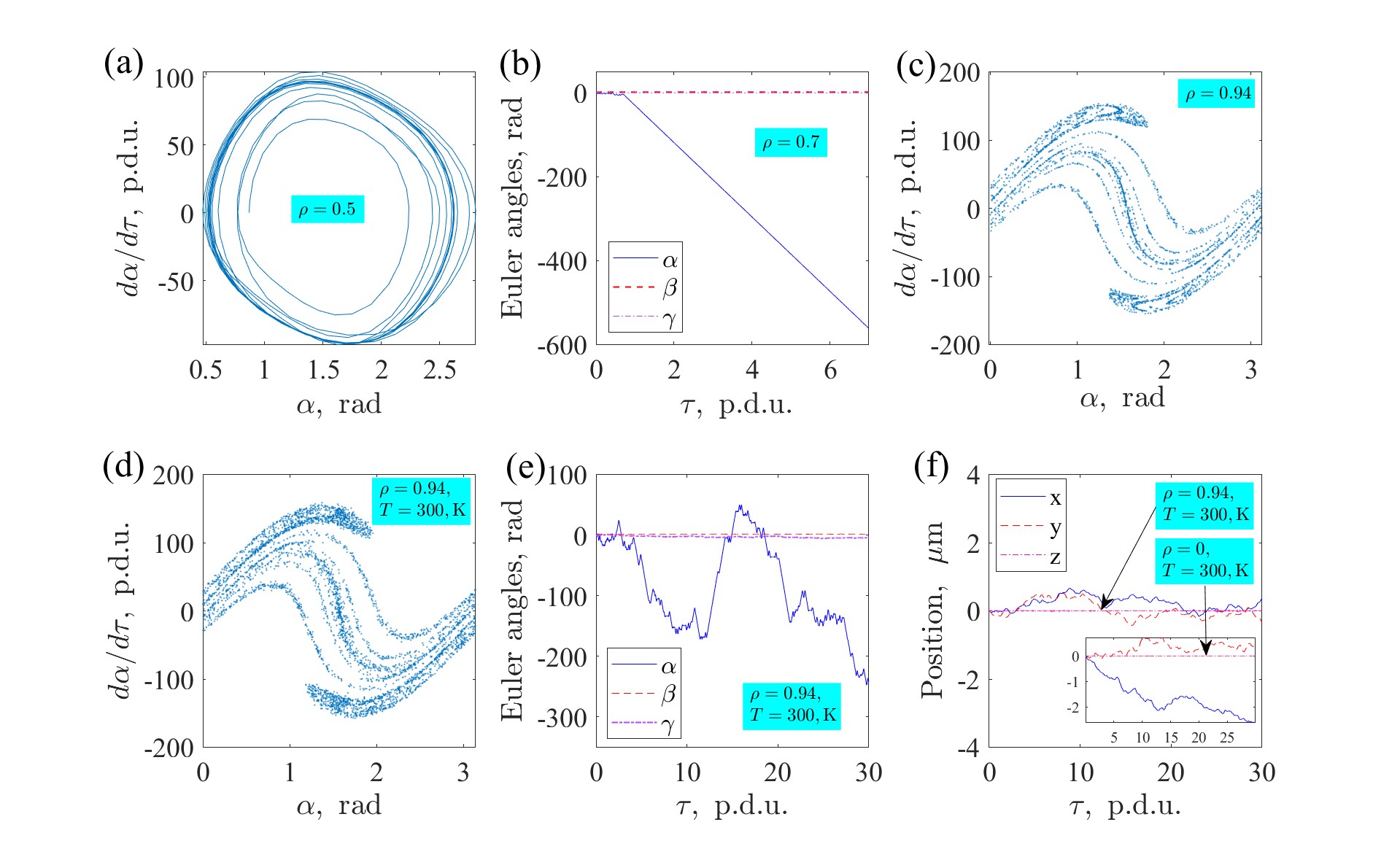}
\caption{Dynamics of dielectric spheroid with time-modulated optical force and torque. (a) Oscillatory limit cycle at $\rho=0.5, T= 0~{\rm K}$. (b) Rotational limit cycle at $\rho=0.7, T= 0~{\rm K}$. (c) Poincar\'e map of the strange attractor at $\rho=0.94, T= 0~{\rm K}$. (d) Poincar\'e map of the strange attractor at $\rho=0.94, T= 300~{\rm K}$. (e) Stochastic trajectory of the Euler angles at $\rho=0.94, T= 300~{\rm K}$. (f) Stochastic trajectory in position subspace at $\rho=0.94, T= 300~{\rm K}$. The inset in subplot~(f) shows Brownian dynamics for $\rho=0, T= 300~{\rm K}$ in the same axes. }
\label{fig3}
\end{figure*}

Before proceeding to optomechanical chaos we would like to stress that the map between Eq.~\eqref{motion3} and our optomechanical model is not a one-to-one correspondence because the motion of dielectric spheroid occurs in a larger configuration space. Any solution of Eq.~\eqref{motion3} may be unstable with respect to perturbations in $\beta, \gamma, x, y,$ and $z$. Furthermore, in a realistic optomecanical set-ups the particle is also subject to stochastic Brownian force arising from fluctuations that intensify with increasing temperature. In what follows, we are going to check whether the chaotic dynamics controlled by Eq.~\eqref{motion3} is feasible with spheroidal dielectric particles. To do that, we compare the results of the first principle 3D simulations, see Appendix A, against findings by Leven and Koch \cite{leven1981chaotic} who investigated the effect of $\rho$ on the dynamic picture controlled by Eq.~\eqref{motion3} while keeping $b=0.15$ and $\Omega=1.56$. It is shown in \cite{leven1981chaotic} that as $\rho$ increases, the dynamics exhibits a cascade of bifurcations that lead to chaotic motion. In our model $b=0.15$ is granted by choosing optogeometric and material parameters, while $\Omega=1.56$ can be obtained by setting the modulation frequency $\omega=41\cdot 10^{6}~ {\rm rad/sec}$.

According to \cite{leven1981chaotic}, if $\rho<0.32$ then there exists only a single stable attractor $\theta=0$, $d \theta/dt=0$. As the modulation strength increases, e.g. $\rho=0.5$, there exists a stable limit cycle in which the angle $\alpha$ changes with period $T_p=4\pi/\Omega$. This limit cycle also occurs in our model; see Fig.~\ref{fig3}~(a). At $\rho=0.7$ this limit cycle becomes unstable as bifurcation results in two stable rotational limit cycles with opposite directions of motion. The motion in one of the two rotational limit cycles is shown in Fig.~\ref{fig3}~(b) in the form of the temporal dependence of the Euler angles. At $\rho>0.92$ the system does not have fix-points and limit cycles and the motion limits to a strange attractor. The corresponding solution of our model is demonstrated in Fig.~\ref{fig3}~(c) in the form of Poincar\'e map, i.e. by plotting
 $\alpha$ and $d\alpha/d\tau$ of the particle at times that
are multiples of $2\pi/\Omega$. Interestingly, if the initial condition is taken in the equilibrium point of the unperturbed systems, the  trajectory immediately settles on the strange attractor when the modulation is switched on. At the same time, longitudinal motion along the $z$-axis does not occur, as the position in $z$ remains stable. This is because the particle is trapped in one of the anti-nodes of the interfering counter-propagating waves. In our set-up the anti-nodes are located at $z=n\lambda/2, \ n=\ldots,-1, 0, 1, \ldots$.  In Fig. \ref{fig3}~(d) we show the system's dynamics with account of the stochastic Brownian force at temperature $T=300~{\rm K}$. The stochastic dynamics was simulated by solving Langevin equations \cite{volpe2013simulation} 
taking into account Brownian
force and torque according to \cite{ Loewen1994, morillo2019brownian}. One can see in Fig.~\ref{fig3}~(d) that the strange attractor persists at room temperature $T=300~{\rm K}$. At the same time, fluctuations in  $\beta$ and $\gamma$ remain negligible, see~Fig.~\ref{fig3}~(e). Note, however, that the Brownian force leads to diffusive lateral motion in the $x0y$ plane, as shown in Fig.~\ref{fig3}~(f), because diffusion is not counteracted by a localizing optical force. This effect is not related to dynamic chaos, as seen from the trajectory in the inset to Fig.~\ref{fig3}~(f) where we show the results in the absence of time-modulation, $\rho=0$, at $T=300~\rm{K}$. By comparing the main subplot in Fig.~\ref{fig3}~(f) against the inset, one can see that the lateral motion is Brownian diffusion decoupled from the chaotic tumbling because the torque is independent of $x$ and $y$ for plane waves propagating in the $z$-direction. It is also seen from Fig.~\ref{fig3}~(f) that at both zero and finite temperatures, the motion remains localized with respect to the  $z$-axis as the particle remains trapped in the anti-node despite the thermal noise.

\section{Conclusion} We considered a spheroidal dielectric particle subject to optical radiation force and torque induced by counter-propagating plane waves. It is found that with certain values of parameters the rotational dynamics can be mapped onto a parametrically driven gravitational oscillator, which is known as a classical model leading to deterministic chaos. It is demonstrated that precessional tumbling of the particle limits to a strange attractor. 
The values of parameters that result in the strange attractor can be achieved in a realistic physical experiment. It should be pointed out that the radiant flux density $W_0=1072~{\rm mW/\mu m^2}$ is sufficient to activate two-photon absorption in silicon 
with coefficient $\beta=1.3~{\rm cm/GW}$, see \cite{Bristow2007}.
Two-photon absorption can heat the particle, resulting in a change in its geometry and optical properties.
The temperature increase can be estimated using the capacitance of an isolated prolate spheroid \cite{Carslaw1986} with a small Biot number ${\rm Bi}=5.8\times 10^{-5}$ which corresponds to the considered silicon particle in air. This estimate yields $\Delta T \approx 7~{\rm K}$, which does not significantly alter the optogeometric parameters. The value $W_0=1072~{\rm mW/\mu m^2}$ can
be obtained as the peak intensity of a Gaussian beam produced by a $16.8~{\rm W}$ laser with the hot-spot waist radius $w_0= \sqrt{10}~{\rm \mu m}$, which is larger than the size of the diffusion region shown in Fig.~\ref{fig3}~(f).
The evolution times in Fig.~\ref{fig3}~(d) and Fig.~\ref{fig3}~(f) are the same. Therefore, despite diffusion, the particle
remains in the beam hot-spot long enough to observe the strange attractor shown in Fig.~\ref{fig3}~(d).
At the same time, the modulation frequency $\omega=41\cdot 10^{6}~ {\rm rad/sec}$ is well within the range of standard acousto-optical modulators.

This work was supported by Russian Science Foundation Grant No.
22-12-00070-P.

\bibliography{DNMaksimov}

@Article{barber1975scattering,
  author    = {Barber, Peter and Yeh, Cavour},
  title     = {Scattering of electromagnetic waves by arbitrarily shaped dielectric bodies},
  journal   = {Applied optics},
  year      = {1975},
  volume    = {14},
  number    = {12},
  pages     = {2864--2872},
  publisher = {Optica Publishing Group},
}

@article{Yan2007,
  title = {Transverse trapping forces of focused Gaussian beam on ellipsoidal particles},
  volume = {24},
  ISSN = {1520-8540},
  url = {http://dx.doi.org/10.1364/JOSAB.24.001596},
  DOI = {10.1364/josab.24.001596},
  number = {7},
  journal = {Journal of the Optical Society of America B},
  publisher = {Optica Publishing Group},
  author = {Yan,  Shaohui and Yao,  Baoli},
  year = {2007},
  month = jun,
  pages = {1596}
}

@Article{Simpson2007,
  author    = {Simpson, Stephen H. and Hanna, Simon},
  journal   = {Journal of the Optical Society of America A},
  title     = {Optical trapping of spheroidal particles in {Gaussian} beams},
  year      = {2007},
  issn      = {1520-8532},
  month     = feb,
  number    = {2},
  pages     = {430-443},
  volume    = {24},
  doi       = {10.1364/josaa.24.000430},
  publisher = {Optica Publishing Group},
  url       = {http://dx.doi.org/10.1364/JOSAA.24.000430},
}

@Book{Mishchenko2002,
  author    = {Mishchenko, Michael I and Travis, Larry D and Lacis, Andrew A},
  publisher = {{Cambridge University}},
  title     = {Scattering, absorption, and emission of light by small particles},
  year      = {2002},
}

@Article{Li2016,
  author    = {Li, Manman and Yan, Shaohui and Yao, Baoli and Liang, Yansheng and Han, Guoxia and Zhang, Peng},
  journal   = {Journal of the Optical Society of America A},
  title     = {Optical trapping force and torque on spheroidal {Rayleigh} particles with arbitrary spatial orientations},
  year      = {2016},
  issn      = {1520-8532},
  month     = jun,
  number    = {7},
  pages     = {1341},
  volume    = {33},
  doi       = {10.1364/josaa.33.001341},
  publisher = {Optica Publishing Group},
  url       = {http://dx.doi.org/10.1364/JOSAA.33.001341},
}

@Article{Reimann2018,
  author    = {Reimann, RenÃ© and Doderer, Michael and Hebestreit, Erik and Diehl, Rozenn and Frimmer, Martin and Windey, Dominik and Tebbenjohanns, Felix and Novotny, Lukas},
  journal   = {Physical Review Letters},
  title     = {{GHz} Rotation of an Optically Trapped Nanoparticle in Vacuum},
  year      = {2018},
  issn      = {1079-7114},
  month     = jul,
  number    = {3},
  pages     = {033602},
  volume    = {121},
  doi       = {10.1103/physrevlett.121.033602},
  publisher = {American Physical Society (APS)},
  url       = {http://dx.doi.org/10.1103/PhysRevLett.121.033602},
}

@Article{Svak2018,
  author    = {Svak, V and Brzobohat{\`y}, O and {\v{S}}iler, M and J{\'a}kl, P and Ka{\v{n}}ka, J and Zem{\'a}nek, P and Simpson, SH},
  journal   = {Nature Communications},
  title     = {Transverse spin forces and non-equilibrium particle dynamics in a circularly polarized vacuum optical trap},
  year      = {2018},
  issn      = {2041-1723},
  month     = dec,
  number    = {1},
  pages     = {5453},
  volume    = {9},
  doi       = {10.1038/s41467-018-07866-8},
  publisher = {Springer Science and Business Media LLC},
  url       = {http://dx.doi.org/10.1038/s41467-018-07866-8},
}

@Article{Neves2019,
  author    = {Antonio Alvaro Ranha Neves and Carlos Lenz Cesar},
  journal   = {Journal of the Optical Society of America B},
  title     = {Analytical calculation of optical forces on spherical particles in optical tweezers: tutorial},
  year      = {2019},
  month     = {may},
  number    = {6},
  pages     = {1525},
  volume    = {36},
  doi       = {10.1364/josab.36.001525},
  publisher = {The Optical Society},
}

@Article{Qu2015,
  author    = {Qu, Tan and Wu, Zhen-Sen and Shang, Qing-Chao and Li, Zheng-Jun and Bai, Lu and Gong, Lei},
  journal   = {Journal of Quantitative Spectroscopy and Radiative Transfer},
  title     = {Analysis of the radiation force of a {Laguerre-Gaussian} vortex beam exerted on an uniaxial anisotropic sphere},
  year      = {2015},
  pages     = {103--113},
  volume    = {162},
  publisher = {Elsevier},
}

@InProceedings{Edlund2022,
  author       = {Edlund, Connor and Shrivastava, Rachit and Salapaka, Murti V},
  booktitle    = {2022 American Control Conference (ACC)},
  title        = {Orientation of an Optically Trapped Non-Spherical Micro-Particle using Iterative Learning Control},
  year         = {2022},
  organization = {IEEE},
  pages        = {4764--4771},
}

@Article{Nalimov2020,
  author    = {Nalimov, AG and Kotlyar, VV},
  journal   = {Optik},
  title     = {Rotation of an ellipsoidal dielectric particle in the focus of a circularly polarized {Gaussian} beam},
  year      = {2020},
  pages     = {165479},
  volume    = {222},
  publisher = {Elsevier},
}

@Article{Chang2014,
  author    = {Chang, Cheong Bong and Huang, Wei-Xi and Lee, Kyung Heon and Sung, Hyung Jin},
  journal   = {Physics of Fluids},
  title     = {Optical separation of ellipsoidal particles in a uniform flow},
  year      = {2014},
  number    = {6},
  volume    = {26},
  publisher = {AIP Publishing},
}

@Article{Jakl2014,
  author    = {J{\'a}kl, Petr and Arzola, Alejandro V and {\v{S}}iler, Martin and Chv{\'a}tal, Luk{\'a}{\v{s}} and Volke-Sep{\'u}lveda, Karen and Zem{\'a}nek, Pavel},
  journal   = {Optics express},
  title     = {Optical sorting of nonspherical and living microobjects in moving interference structures},
  year      = {2014},
  number    = {24},
  pages     = {29746--29760},
  volume    = {22},
  publisher = {Optica Publishing Group},
}

@Article{Mihiretie2014,
  author    = {Mihiretie, BM and Snabre, P and Loudet, J -C and Pouligny, B},
  journal   = {The European Physical Journal E},
  title     = {Optically driven oscillations of ellipsoidal particles. Part I: Experimental observations},
  year      = {2014},
  pages     = {1--17},
  volume    = {37},
  publisher = {Springer},
}

@Article{Simpson2010,
  author    = {Simpson, Stephen H and Hanna, Simon},
  journal   = {Physical Review E},
  title     = {First-order nonconservative motion of optically trapped nonspherical particles},
  year      = {2010},
  number    = {3},
  pages     = {031141},
  volume    = {82},
  publisher = {APS},
}

@Article{Simpson2014,
  author    = {Simpson, SH},
  journal   = {Journal of Quantitative Spectroscopy and Radiative Transfer},
  title     = {Inhomogeneous and anisotropic particles in optical traps: Physical behaviour and applications},
  year      = {2014},
  pages     = {81--99},
  volume    = {146},
  publisher = {Elsevier},
}

@Article{Xu2008,
  author    = {Xu, Feng and Lock, James A and Gouesbet, G{\'e}rard and Tropea, Cameron},
  journal   = {Physical Review A},
  title     = {Radiation torque exerted on a spheroid: Analytical solution},
  year      = {2008},
  number    = {1},
  pages     = {013843},
  volume    = {78},
  publisher = {APS},
}

@Article{Hoang2016,
  author    = {Hoang, Thai M and Ma, Yue and Ahn, Jonghoon and Bang, Jaehoon and Robicheaux, F and Yin, Zhang-Qi and Li, Tongcang},
  journal   = {Physical review letters},
  title     = {Torsional optomechanics of a levitated nonspherical nanoparticle},
  year      = {2016},
  number    = {12},
  pages     = {123604},
  volume    = {117},
  publisher = {APS},
}

@Article{Perrin1934,
  author  = {Perrin, E},
  journal = {J. Phys. Radium},
  title   = {Dispersion dielectrique pour des molecules ellipsoidales},
  year    = {1934},
  pages   = {497},
  volume  = {5},
}

@Article{Mihiretie2012,
  author    = {Mihiretie, B. M. and Snabre, P. and Loudet, J. C. and Pouligny, B.},
  journal   = {Europhysics Letters},
  title     = {Radiation pressure makes ellipsoidal particles tumble},
  year      = {2012},
  issn      = {1286-4854},
  month     = nov,
  number    = {4},
  pages     = {48005},
  volume    = {100},
  doi       = {10.1209/0295-5075/100/48005},
  publisher = {IOP Publishing},
}

@Book{Lichtenberg2013,
  author    = {Lichtenberg, A J and Lieberman, M A},
  publisher = {Springer Science \& Business Media},
  title     = {Regular and chaotic dynamics},
  year      = {2013},
  volume    = {38},
}

@Article{Simpson2021,
  author    = {Simpson, Stephen H and Arita, Yoshihiko and Dholakia, Kishan and Zem{\'a}nek, Pavel},
  journal   = {Physical Review A},
  title     = {Stochastic {Hopf} bifurcations in vacuum optical tweezers},
  year      = {2021},
  issn      = {2469-9934},
  month     = oct,
  number    = {4},
  pages     = {043518},
  volume    = {104},
  doi       = {10.1103/physreva.104.043518},
  publisher = {American Physical Society (APS)},
}

@Article{Zielinska2023,
  author    = {Zieli{\'n}ska, Joanna A and van der Laan, Fons and Norrman, Andreas and Rimlinger, Matthieu and Reimann, Rene and Novotny, Lukas and Frimmer, Martin},
  journal   = {Physical Review Letters},
  title     = {Controlling Optomechanical Libration with the Degree of Polarization},
  year      = {2023},
  issn      = {1079-7114},
  month     = may,
  number    = {20},
  pages     = {203603},
  volume    = {130},
  doi       = {10.1103/physrevlett.130.203603},
  publisher = {American Physical Society (APS)},
}

@Article{Polimeno2018,
  author    = {Polimeno, Paolo and Magazzu, Alessandro and Iati, Maria Antonia and Patti, Francesco and Saija, Rosalba and Boschi, Cristian Degli Esposti and Donato, Maria Grazia and Gucciardi, Pietro G and Jones, Philip H and Volpe, Giovanni and Marag{\`o}, Onofrio M.},
  journal   = {Journal of Quantitative Spectroscopy and Radiative Transfer},
  title     = {Optical tweezers and their applications},
  year      = {2018},
  issn      = {0022-4073},
  month     = oct,
  number    = {131-150},
  pages     = {131--150},
  volume    = {218},
  doi       = {10.1016/j.jqsrt.2018.07.013},
  publisher = {Elsevier BV},
}

@Article{Pesce2020,
  author    = {Pesce, Giuseppe and Jones, Philip H and Marag{\`o}, Onofrio M and Volpe, Giovanni},
  journal   = {The European Physical Journal Plus},
  title     = {Optical tweezers: theory and practice},
  year      = {2020},
  issn      = {2190-5444},
  month     = dec,
  number    = {12},
  pages     = {949},
  volume    = {135},
  doi       = {10.1140/epjp/s13360-020-00843-5},
  publisher = {Springer Science and Business Media LLC},
}

@Article{bang2020five,
  author    = {Bang, Jaehoon and Seberson, Troy and Ju, Peng and Ahn, Jonghoon and Xu, Zhujing and Gao, Xingyu and Robicheaux, Francis and Li, Tongcang},
  journal   = {Physical Review Research},
  title     = {Five-dimensional cooling and nonlinear dynamics of an optically levitated nanodumbbell},
  year      = {2020},
  number    = {4},
  pages     = {043054},
  volume    = {2},
  publisher = {APS},
}

@Article{zeng2023gradient,
  author    = {Zeng, Kai and Pu, Junji and Xu, Xiangming and Wu, Yulie and Xiao, Dingbang and Wu, Xuezhong},
  journal   = {Optics Express},
  title     = {Gradient torque and its effect on rotational dynamics of optically trapped non-spherical particles in the elliptic Gaussian beam},
  year      = {2023},
  number    = {10},
  pages     = {16582--16592},
  volume    = {31},
  publisher = {Optica Publishing Group},
}

@Article{hoang2016torsional,
  author    = {Hoang, Thai M and Ma, Yue and Ahn, Jonghoon and Bang, Jaehoon and Robicheaux, F and Yin, Zhang-Qi and Li, Tongcang},
  journal   = {Physical review letters},
  title     = {Torsional optomechanics of a levitated nonspherical nanoparticle},
  year      = {2016},
  number    = {12},
  pages     = {123604},
  volume    = {117},
  publisher = {APS},
}

@Article{Loewen1994,
  author    = {L\"owen, Hartmut},
  journal   = {Physical Review E},
  title     = {Brownian dynamics of hard spherocylinders},
  year      = {1994},
  issn      = {1095-3787},
  month     = aug,
  number    = {2},
  pages     = {1232--1242},
  volume    = {50},
  doi       = {10.1103/physreve.50.1232},
  publisher = {American Physical Society (APS)},
}

@Article{morillo2019brownian,
  author    = {Morillo, Neftal{\'\i} and Patti, Alessandro and Cuetos, Alejandro},
  journal   = {The Journal of Chemical Physics},
  title     = {Brownian dynamics simulations of oblate and prolate colloidal particles in nematic liquid crystals},
  year      = {2019},
  number    = {20},
  volume    = {150},
  publisher = {AIP Publishing},
}

@Article{bakemeier2015route,
  author    = {Bakemeier, L and Alvermann, A and Fehske, H},
  journal   = {Physical review letters},
  title     = {Route to chaos in optomechanics},
  year      = {2015},
  number    = {1},
  pages     = {013601},
  volume    = {114},
  publisher = {APS},
}

@Article{volpe2013simulation,
  author    = {Volpe, Giorgio and Volpe, Giovanni},
  journal   = {American Journal of Physics},
  title     = {Simulation of a {Brownian} particle in an optical trap},
  year      = {2013},
  number    = {3},
  pages     = {224--230},
  volume    = {81},
  publisher = {AIP Publishing},
}

@Article{yang2025optical,
  author    = {Yang, Meng and Shi, Yuzhi and Song, Qinghua and Wei, Zeyong and Dun, Xiong and Wang, Zhiming and Wang, Zhanshan and Qiu, Cheng-Wei and Zhang, Hui and Cheng, Xinbin},
  journal   = {Light: Science \& Applications},
  title     = {Optical sorting: past, present and future},
  year      = {2025},
  number    = {1},
  pages     = {103},
  volume    = {14},
  publisher = {Nature Publishing Group UK London},
}

@Article{roque2020nonlinear,
  author    = {Roque, Thales Figueiredo and Marquardt, Florian and Yevtushenko, Oleg M},
  journal   = {New Journal of Physics},
  title     = {Nonlinear dynamics of weakly dissipative optomechanical systems},
  year      = {2020},
  number    = {1},
  pages     = {013049},
  volume    = {22},
  publisher = {IOP Publishing},
}

@Article{Zhu2023,
  author    = {Zhu, Gui-Lei and Hu, Chang-Sheng and Wu, Ying and L\"u, Xin-You},
  journal   = {Fundamental Research},
  title     = {Cavity optomechanical chaos},
  year      = {2023},
  issn      = {2667-3258},
  month     = jan,
  number    = {1},
  pages     = {63--74},
  volume    = {3},
  doi       = {10.1016/j.fmre.2022.07.012},
  publisher = {Elsevier BV},
}

@Article{Zhang2024b,
  author    = {Zhang, Jinlian and Orszag, Miguel and Xiao, Min and Jiang, Xiaoshun and Lin, Qing and He, Bing},
  journal   = {Physical Review Letters},
  title     = {Highly Correlated Optomechanical Oscillations Manifested by an Anomalous Stabilization},
  year      = {2024},
  issn      = {1079-7114},
  month     = sep,
  number    = {10},
  pages     = {103602},
  volume    = {133},
  doi       = {10.1103/physrevlett.133.103602},
  publisher = {American Physical Society (APS)},
}

@Article{Das2023,
  author    = {Das, Soumya Ranjan and Majumder, Sourav and Sahu, Sudhir Kumar and Singhal, Ujjawal and Bera, Tanmoy and Singh, Vibhor},
  journal   = {Physical Review Letters},
  title     = {Instabilities near Ultrastrong Coupling in a Microwave Optomechanical Cavity},
  year      = {2023},
  issn      = {1079-7114},
  month     = aug,
  number    = {6},
  pages     = {067001},
  volume    = {131},
  doi       = {10.1103/physrevlett.131.067001},
  publisher = {American Physical Society (APS)},
}

@Article{Xu2024,
  author    = {Xu, Xiangming and Zhu, Huatao and Chen, Shuwen and Li, Feiyu and Zhang, Xin},
  journal   = {Optics Express},
  title     = {Nonlinear dynamics of cavity optomechanical-thermal systems},
  year      = {2024},
  issn      = {1094-4087},
  month     = feb,
  number    = {5},
  pages     = {7611},
  volume    = {32},
  doi       = {10.1364/oe.515095},
  publisher = {Optica Publishing Group},
}

@Article{fu2022optomechanically,
  author    = {Fu, Zhoutian and Yang, Lan},
  journal   = {Physical Review A},
  title     = {Optomechanically induced thermal bistability in an optical microresonator},
  year      = {2022},
  number    = {6},
  pages     = {L061504},
  volume    = {105},
  publisher = {APS},
}

@Article{Ma2020,
  author    = {Ma, Jinyong and Qin, Jiayi and Campbell, Geoff T. and Guccione, Giovanni and Lecamwasam, Ruvi and Buchler, Ben C. and Lam, Ping Koy},
  journal   = {Communications Physics},
  title     = {Observation of nonlinear dynamics in an optical levitation system},
  year      = {2020},
  issn      = {2399-3650},
  month     = nov,
  number    = {1},
  pages     = {197},
  volume    = {3},
  doi       = {10.1038/s42005-020-00467-2},
  publisher = {Springer Science and Business Media LLC},
}

@Article{bibak2023dissipative,
  author    = {Bibak, Fatemeh and Deli{\'c}, Uro{\v{s}} and Aspelmeyer, Markus and Daki{\'c}, Borivoje},
  journal   = {Physical Review A},
  title     = {Dissipative phase transitions in optomechanical systems},
  year      = {2023},
  number    = {5},
  pages     = {053505},
  volume    = {107},
  publisher = {APS},
}

@Article{Liang2024,
  author    = {Liang, Jing-Yu and Long, Dan and Wang, Min and Hu, Yun-Qi and Du, Chun-Guang and Yang, Lan and Long, Gui-Lu},
  journal   = {New Journal of Physics},
  title     = {Observation of limit torus and catastrophe point in optomechanical systems},
  year      = {2024},
  issn      = {1367-2630},
  month     = oct,
  number    = {10},
  pages     = {103001},
  volume    = {26},
  doi       = {10.1088/1367-2630/ad7e49},
  publisher = {IOP Publishing},
}

@Article{Li2023a,
  author    = {Li, Wenlin and Cheng, Jiong and Gong, Wei-jiang and Li, Jie},
  journal   = {Physical Review A},
  title     = {Nonlinear self-sustaining dynamics in cavity magnomechanics},
  year      = {2023},
  issn      = {2469-9934},
  month     = sep,
  number    = {3},
  pages     = {033518},
  volume    = {108},
  doi       = {10.1103/physreva.108.033518},
  publisher = {American Physical Society (APS)},
}

@Article{Shen2022,
  author    = {Shen, Rui-Chang and Li, Jie and Fan, Zhi-Yuan and Wang, Yi-Pu and You, J.?Q.},
  journal   = {Physical Review Letters},
  title     = {Mechanical Bistability in Kerr-modified Cavity Magnomechanics},
  year      = {2022},
  issn      = {1079-7114},
  month     = sep,
  number    = {12},
  pages     = {123601},
  volume    = {129},
  doi       = {10.1103/physrevlett.129.123601},
  publisher = {American Physical Society (APS)},
}

@Article{Marquardt2006,
  author    = {Marquardt, Florian and Harris, J. G. E. and Girvin, S. M.},
  journal   = {Physical Review Letters},
  title     = {Dynamical Multistability Induced by Radiation Pressure in High-Finesse Micromechanical Optical Cavities},
  year      = {2006},
  issn      = {1079-7114},
  month     = mar,
  number    = {10},
  pages     = {103901},
  volume    = {96},
  doi       = {10.1103/physrevlett.96.103901},
  publisher = {American Physical Society (APS)},
}

@Article{ludwig2008optomechanical,
  author    = {Ludwig, Max and Kubala, Bj{\"o}rn and Marquardt, Florian},
  journal   = {New Journal of Physics},
  title     = {The optomechanical instability in the quantum regime},
  year      = {2008},
  number    = {9},
  pages     = {095013},
  volume    = {10},
  publisher = {IOP Publishing},
}

@Article{lorch2014laser,
  author    = {L{\"o}rch, Niels and Qian, Jiang and Clerk, Aashish and Marquardt, Florian and Hammerer, Klemens},
  journal   = {Physical Review X},
  title     = {Laser theory for optomechanics: limit cycles in the quantum regime},
  year      = {2014},
  number    = {1},
  pages     = {011015},
  volume    = {4},
  publisher = {APS},
}

@Article{djorwe2018frequency,
  author    = {Djorwe, P and Pennec, Yan and Djafari-Rouhani, Bahram},
  journal   = {Physical Review E},
  title     = {Frequency locking and controllable chaos through exceptional points in optomechanics},
  year      = {2018},
  number    = {3},
  pages     = {032201},
  volume    = {98},
  publisher = {APS},
}

@Article{Zhang2024c,
  author    = {Zhang, Deng-Wei and Zheng, Li-Li and Wang, Mei and Zhou, Yuan and L\"u, Xin-You},
  journal   = {Physical Review A},
  title     = {Loss-induced chaos in a double-cavity optomechanical system},
  year      = {2024},
  issn      = {2469-9934},
  month     = feb,
  number    = {2},
  pages     = {023529},
  volume    = {109},
  doi       = {10.1103/physreva.109.023529},
  publisher = {American Physical Society (APS)},
}

@Article{Hu2021,
  author    = {Hu, Yong and Ding, Shulin and Qin, Yingchun and Gu, Jiaxin and Wan, Wenjie and Xiao, Min and Jiang, Xiaoshun},
  journal   = {Physical Review Letters},
  title     = {Generation of Optical Frequency Comb via Giant Optomechanical Oscillation},
  year      = {2021},
  issn      = {1079-7114},
  month     = sep,
  number    = {13},
  pages     = {134301},
  volume    = {127},
  doi       = {10.1103/physrevlett.127.134301},
  publisher = {American Physical Society (APS)},
}

@Article{Saiko2025,
  author    = {Saiko, A.P. and Rusetsky, G.A. and Markevich, S.A. and Fedaruk, R.},
  journal   = {Physics Letters A},
  title     = {Nonlinear optomechanical systems with quasi-periodic and chaotic dynamics},
  year      = {2025},
  issn      = {0375-9601},
  month     = jun,
  pages     = {130462},
  volume    = {544},
  doi       = {10.1016/j.physleta.2025.130462},
  publisher = {Elsevier BV},
}

@Article{Carmon2007,
  author    = {Carmon, Tal and Cross, M. C. and Vahala, Kerry J.},
  journal   = {Physical Review Letters},
  title     = {Chaotic Quivering of Micron-Scaled On-Chip Resonators Excited by Centrifugal Optical Pressure},
  year      = {2007},
  issn      = {1079-7114},
  month     = apr,
  number    = {16},
  pages     = {167203},
  volume    = {98},
  doi       = {10.1103/physrevlett.98.167203},
  publisher = {American Physical Society (APS)},
}

@Article{NavarroUrrios2017,
  author    = {Navarro-Urrios, Daniel and Capuj, Nestor E. and Colombano, Mart\'{\i}n F. and Garc\'{\i}a, P. David and Sledzinska, Marianna and Alzina, Francesc and Griol, Amadeu and Mart\'{\i}nez, Alejandro and Sotomayor-Torres, Clivia M.},
  journal   = {Nature Communications},
  title     = {Nonlinear dynamics and chaos in an optomechanical beam},
  year      = {2017},
  issn      = {2041-1723},
  month     = apr,
  number    = {1},
  pages     = {14965},
  volume    = {8},
  doi       = {10.1038/ncomms14965},
  publisher = {Springer Science and Business Media LLC},
}

@Article{Aspelmeyer2014,
  author    = {Aspelmeyer, Markus and Kippenberg, Tobias J. and Marquardt, Florian},
  journal   = {Reviews of Modern Physics},
  title     = {Cavity optomechanics},
  year      = {2014},
  issn      = {1539-0756},
  month     = dec,
  number    = {4},
  pages     = {1391--1452},
  volume    = {86},
  doi       = {10.1103/revmodphys.86.1391},
  publisher = {American Physical Society (APS)},
}

@Article{Zhang2021a,
  author    = {Zhang, Jing and Peng, Bo and Kim, Seunghwi and Monifi, Faraz and Jiang, Xuefeng and Li, Yihang and Yu, Peng and Liu, Lianqing and Liu, Yu-xi and Al{\'u}, Andrea and Yang, Lan},
  journal   = {Nature},
  title     = {Optomechanical dissipative solitons},
  year      = {2021},
  issn      = {1476-4687},
  month     = dec,
  number    = {7887},
  pages     = {75--80},
  volume    = {600},
  doi       = {10.1038/s41586-021-04012-1},
  publisher = {Springer Science and Business Media LLC},
}

@Article{Liu2024,
  author    = {Liu, Yilou and Zhao, Rui-Shan and Zhang, Kai-Kai and Jia, Ziyu and Wan, Ren-Gang and Sun, Hui and Yang, Wen-Xing and Xie, Xiao-Tao},
  journal   = {Chaos, Solitons and Fractals},
  title     = {Optical frequency combs and chaos in a hybrid atom-cavity optomagnonical system via the synergy of double-probe fields},
  year      = {2024},
  issn      = {0960-0779},
  month     = nov,
  pages     = {115557},
  volume    = {188},
  doi       = {10.1016/j.chaos.2024.115557},
  publisher = {Elsevier BV},
}

@Book{gitterman2010chaotic,
  author    = {Gitterman, Moshe},
  publisher = {World Scientific},
  title     = {The Chaotic Pendulum},
  year      = {2010},
}

@Article{leven1981chaotic,
  author    = {Leven, RW and Koch, BP},
  journal   = {Physics Letters A},
  title     = {Chaotic behaviour of a parametrically excited damped pendulum},
  year      = {1981},
  number    = {2},
  pages     = {71--74},
  volume    = {86},
  publisher = {Elsevier},
}

\appendix

\section{Simulating particle dynamics}

\subsection{ Optical radiation force}

The Cartesian components of the net radiation force ${\bf F}_{\rm rad}$ acting on the spheroid are calculated as the integral of the electromgnetic stress tensor \cite{Neves2019} over the surface of the particle
\begin{equation}\label{force}
F_j^{\scs{\rm (rad)}}=\oint T_{j,j'} dS_{j'},
\end{equation}
where $T_{j,j'}$ are the components of the stress tensor. The components of the stress tensor are given by
\begin{align}\label{tensor}
   & T_{j,j'}=\epsilon_0\epsilon E_{j}E_{j'}+
    \mu_0\mu H_{j}H_{j'} \nonumber \\
    & -\frac{1}{2}\delta_{j,j'}\left(
    \epsilon_0\epsilon |\bf E|^2+\mu_0\mu|H|^2
    \right),
\end{align}
where $\epsilon_0, \mu_0$ are the electric permittivity and the permeability of vacuum,  $\epsilon, \mu$ are the permittivity and permeability of the particle and $\bf E$ and $\bf H$ are the electric and magnetic fields, respectively.
The electromagnetic torque $\bf{M}_{\rm rad}$  is calculated as a surface integral \cite{Simpson2007}
\begin{equation}\label{torquesup}
    {\bf M}_{\rm rad}=\oint ({\bf r}\times \widehat{T})\cdot d{\bf S},
\end{equation}
where ${\bf r}$ are the Cartesian coordinates in the laboratory reference frame.

\subsection{ Stokes force} The Stokes force acting on the spheroidal particle is given by the following expression
\begin{equation}
{\bf F}_{\scs{\rm S}}=-\hat{\gamma}_{\rm tr}{\bf {v}},
\end{equation}
where {\bf v} is the velocity of the particle, and $\hat{\gamma}_{\rm tr}$ is the matrix of the Perrin drag correction factors \cite{Perrin1934}. In the rotating reference frame with the $z$-axis pinned to the axis of the spheroid we have
\begin{equation}
\hat{\gamma}_{\rm tr}=
\left[\begin{array}{ccc}
F_{1} & 0 & 0\\
0 & F_{2} & 0\\
0 & 0 & F_{3}
\end{array}
\right],
\end{equation}
where $F_3$ corresponds to the axis aligned with the semi-major axis of the prolate spheroid. In what follows we use $R_{\scs{\parallel}}$ for the polar radius of the spheroid, and $R_{\perp}$ for the equatorial radius. In a prolate spheroid with $R_{\scs{\parallel}}>R_{\perp}$ the components of $\hat{\gamma}_{\rm tr}$  are calculated as follows
\begin{align}
& F_{1}=32\pi\nu\frac{R_{\scs{\parallel}}^2-R_{\perp}^2}{(2R_{\scs{\parallel}}^2-3R_{\perp}^2)S+2R_{\scs{\parallel}}}, \nonumber  \\
& F_2=F_1,  \nonumber \\
& F_3=
16\pi\nu\frac{R_{\scs{\parallel}}^2-R_{\perp}^2}{(2R_{\scs{\parallel}}^2-R_{\perp}^2)S-2R_{\scs{\parallel}}}
\end{align}
with
\begin{equation}
S=\frac{2}{\sqrt{R_{\scs{\parallel}}^2-R_{\perp}^2}}\ln\left[(R_{\scs{\parallel}}+\sqrt{R_{\scs{\parallel}}^2-R_{\perp}^2})/R_{\perp} \right],
\end{equation}
where $\nu$ is viscosity.

At the same time, the Stokes torque in the rotating reference frame is calculated as
\begin{equation}
{\bf M}_{\scs{\rm S}}=-\hat{\gamma}_{\rm rot}{\bf {v}},
\end{equation}
where
\begin{equation}
\hat{\gamma}_{\rm rot}=
\left[\begin{array}{ccc}
C_{1} & 0 & 0\\
0 & C_{2} & 0 \\
0 & 0 & C_{3}
\end{array}
\right],
\end{equation}
The rotational drag correction factors \cite{Perrin1934} are given by
\begin{align}
& C_{1}=32\pi\nu
\frac{R_{\scs{\parallel}}^4-R_{\perp}^4}{3[(2R_{\scs{\parallel}}^2-R_{\perp}^2)S-2R_{\scs{\parallel}}]}, \nonumber \\
& C_2=C_1,  \nonumber  \\
& C_{3}=32\pi\nu
\frac{R_{\perp}^2(R_{\scs{\parallel}}^2-R_{\perp}^2)}{3[(2R_{\scs{\parallel}}-{R_{\perp}^2 S})}.
\end{align}

\subsection{Brownian force} For simulating the Brownian force we follow the recipe by L\"oven \cite{Loewen1994}. In the rotating reference frame the components of the Brownian force, ${\bf F}_{\rm \scs{B}}=( {\bf F}_{\perp}, F_z)^{\intercal}$,  are given by
\begin{align}
& {\bf F}_{\perp}= \sqrt{\frac{2K_{\scs{\rm B}}T {F_2}}{\Delta t}}(w_1 {\bf n}_1+ w_2 {\bf n_2})  \nonumber \\
& { F}_{z}= \sqrt{\frac{2K_{\scs{\rm B}}T {F_3}}{\Delta t}}w_3,
\end{align}
where $\Delta t$ is the step-size in time, $K_{\scs{\rm B}}$ is Boltzmann's constant, $T$ -- temperature, ${\bf n}_1$ and ${\bf n}_2$ are random unit vectors perpendicular to the semi-major axis such as ${\bf n}_1\cdot {\bf n}_2=0$, and $w_j$ is a white Gaussian noise; $\langle w_j \rangle =0$, $\langle w_j w_{j'} \rangle =\delta_{j,j'}$. 

The components of the Brownian torque, ${\bf M}_{\rm \scs{B}}=( {\bf M}_{\perp}, M_z)^{\intercal}$, are  given by
\begin{align}
& {\bf M}_{\perp}= \sqrt{\frac{2K_{\scs{\rm B}}T {C_2}}{\Delta t}}(v_1 {\bf n}_1+ v_2 {\bf n_2})\nonumber \\
& { M}_{z}= \sqrt{\frac{2K_{\scs{\rm B}}T {C_3}}{\Delta t}}v_3,
\end{align}
where $v_j$ is again white Gaussian noise, $\langle v_j \rangle =0$, $\langle v_j v_{j'} \rangle =\delta_{j,j'}$.

\subsection{ Equations of motion} The equations of motion are Newton's second law of motion
\begin{equation}\label{Ap_eq_1}
m{\bf a}={\bf F}_{\rm rad}+{\bf F}_{\rm \scs{S}}+{\bf F}_{\rm \scs {B}}
\end{equation}
with $m$ as the mass of the particle,
and Euler's equations for rotation of a rigid body
\begin{equation}\label{Ap_eq_2}
\widehat{I}~\frac{d\bf \Omega}{dt}+{\bf  \Omega}\times\widehat{I}{\bf \Omega}={\bf M}_{\rm rad}+{\bf M}_{\rm \scs{S}}+{\bf M}_{\rm \scs {B}},
\end{equation}
where $\bf \Omega$ is the angular velocity and $\widehat{I}$ is the inertia tensor. The inertia tensor is calculated as
\begin{equation}
\widehat{I}=\left[\begin{array}{ccc}
I_{1} & 0 & 0\\
0 & I_{2} & 0 \\
0 & 0 & I_{3}
\end{array}
\right],
\end{equation}
where
\begin{align}
& I_{1}=\frac{4}{15}\pi\rho_0R_{\scs{\parallel}}R_{\scs{\perp}}^2(R_{\scs{\parallel}}^2+R_{\scs{\perp}}^2), \nonumber  \\
& I_2=I_1,  \nonumber \\
& I_3=
\frac{8}{15}\pi\rho_0R_{\scs{\parallel}}R_{\scs{\perp}}^4,
\end{align}
with $\rho_0$ as the mass density. The stochastic differential equations, Eq.~\eqref{Ap_eq_1} and Eq.~\eqref{Ap_eq_2}, can be, simultaneously and consistently, solved numerically with application of the finite-difference scheme from \cite{Loewen1994}.

\end{document}